\documentclass[%
reprint,superscriptaddress,
amsmath,amssymb,aps,floatfix,prl
]{revtex4-2}
\usepackage[hidelinks]{hyperref}
\usepackage{orcidlink}
\usepackage{graphicx}
\usepackage{dcolumn}
\usepackage{bm}

\usepackage{tikz}
\usetikzlibrary{arrows.meta}
\usepackage{pgfplots}
\usepackage{pgfplotstable}
\usepgfplotslibrary{groupplots}
\pgfplotsset{compat=1.11}
\usepackage{xcolor}
\definecolor{darkgreen}{RGB}{0,100,0}

\usepackage[mathlines]{lineno}
\usepackage{ulem}

\begin{document}

\title{Interlayer vortex pairs drive the Berezinskii-Kosterlitz-Thouless transition in the XY bilayer model}

\author{A. Ponticelli \orcidlink{0009-0004-8987-5854}}
 \email{andrea.ponticelli@unina.it}
\affiliation{%
 Dip. di Fisica E. Pancini - Università di Napoli Federico II - I-80126 Napoli, Italy
 }
\affiliation{%
INFN, Sezione di Napoli - Complesso Universitario di Monte S. Angelo - I-80126 Napoli, Italy
}%
\author{L. Salasnich \orcidlink{0000-0003-0817-4753}}
\affiliation{%
 Dipartimento di Fisica e Astronomia “Galileo Galilei”, Universita` di Padova, Via Marzolo 8, 35131 Padova, Italy
 }
\affiliation{%
Istituto Nazionale di Ottica (INO) del Consiglio Nazionale delle Ricerche (CNR), Sezione di Sesto Fiorentino, Via Nello Carrara 2, 50019 Sesto Fiorentino, Italy
}%
\author{A. De Candia \orcidlink{0000-0002-9869-1297}}
\author{G. De Filippis \orcidlink{0000-0003-0557-3556}}
\author{V. Cataudella \orcidlink{0000-0002-1835-1429}}
\author{C. A. Perroni \orcidlink{0000-0002-3316-6782}}
\affiliation{ INFN, Sezione di Napoli - Complesso Universitario di Monte S. Angelo - I-80126 Napoli, Italy }
\affiliation{ SPIN-CNR and Dip. di Fisica E. Pancini - Università di Napoli Federico II - I-80126 Napoli, Italy }

\begin{abstract}

The nature of the Berezinskii-Kosterlitz-Thouless transition
in the XY bilayer model has remained controversial, in particular
regarding the role of topological excitations and the interpretation
of different definitions of the helicity modulus.
For nonzero ferromagnetic interlayer coupling, we identify the
stiffness relevant to the transition through a common twist
applied to both layers, consistent with the surviving symmetry
under simultaneous phase rotations.
Monte Carlo simulations support a transition driven by the
unbinding of composite vortices and antivortices, each formed
by same-sign vortices locked across the two layers.
The stiffness is consistent with a universal jump that,
when normalized per spin, is half the standard single-layer
prediction at the same temperature.
The critical temperatures extracted from stiffness and
correlation-length scaling agree within numerical uncertainties
throughout the investigated coupling range.
Suppressing coincident same-sign interlayer vortices removes
the observed transition signatures over the investigated
temperature range, revealing the sensitivity of critical
behavior to local constraints on vortex configurations.
Together with the confinement of single-layer vortices,
these results provide a microscopic test of the composite-vortex
mechanism, with implications for coupled layered superfluids
and superconductors.
\end{abstract}

\maketitle
\definecolor{darkgreen}{rgb}{0, 0.5, 0}
\newcommand{\antonio}[1]{{\color{darkgreen}{#1}}}

\textit{Introduction.}
Bilayer materials provide a versatile platform in which
collective phases can be highly sensitive to the microscopic arrangement and coupling of the layers.
In twisted bilayer graphene, superconductivity and correlated electronic phases can be controlled through the relative twist angle and pressure-dependent interlayer
coupling~\cite{Cao2018,Yankowitz2019}.
Likewise, changes in layer stacking can switch the magnetic
order of bilayer CrI$_3$~\cite{Song2019}.
These observations motivate minimal models that clarify
how microscopic interlayer configurations influence
collective ordering.

For systems with phase degrees of freedom, the XY bilayer
provides a paradigmatic setting that has attracted
theoretical interest for several decades~\cite{Parga1981}.
Its relevance to high-temperature superconductors stems
from their strongly anisotropic, layered structure, which
motivates effective descriptions in terms of coupled
two-dimensional superconducting
planes~\cite{Cataudella1990,Weber1991,Benfatto2007}.
More recently, ultracold atomic gases have provided
complementary platforms in which two-dimensional Bose
systems and their interlayer Josephson coupling can be
controlled experimentally.
Interlayer tunneling was predicted to promote phase locking
and enhance superfluid coherence~\cite{Mathey_2007},
and these effects have recently been observed in tunable
bilayer Bose gases~\cite{Rydow_2025}.

The bilayer XY model therefore represents a minimal framework to investigate the interplay between dimensionality, interlayer coupling, and topological defects. By analogy with the single-layer XY model, one expects a Berezinskii--Kosterlitz--Thouless (BKT) transition driven by vortex--antivortex unbinding~\cite{Berezinskii1970, Kosterlitz1973, Kosterlitz1974}. However, interlayer coupling introduces relative-phase fluctuations and composite vortices~\cite{Shenoy1995}. Previous studies have investigated vortex confinement~\cite{ZhangFertig2005}, its connection to phase locking and collective stiffness~\cite{Benfatto2008}, and a single BKT transition driven by vortex molecule--antimolecule unbinding in Josephson-coupled Bose mixtures~\cite{Kobayashi2019}.

For the ferromagnetically coupled XY bilayer, a previous Monte Carlo and renormalization-group study~\cite{Bighin2019} reported evidence for two distinct transitions separated by an intermediate paired phase. This interpretation was subsequently challenged by Xiao et al.~\cite{Xiao2025}, whose numerical and analytical results support a single BKT transition and the absence of the intermediate paired phase. Their transition temperatures were obtained from finite-size scaling of correlation length.  

The helicity modulus measures the free-energy response to a phase twist~\cite{Fisher1973}, and its universal jump provides a standard BKT diagnostic~\cite{Nelson1977}. Using a worm algorithm, Masini et al.~\cite{Cinti2025} studied its finite-size scaling in the bilayer XY model for both single-layer and common twists. They applied the standard universal-jump criterion to the total stiffness, while highlighting the need to further clarify this criterion and the resulting phase diagram. These questions motivate a comparison of stiffness and correlation-based diagnostics and a microscopic examination of the critical defects.

\begin{figure}[htbp]
    \centering
    \input{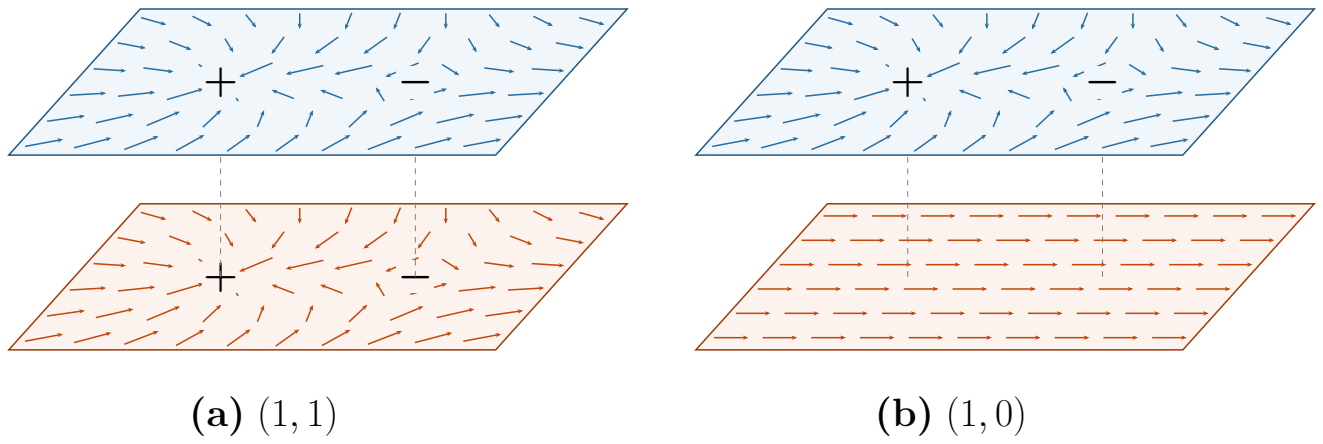}
    \caption{
    Schematic vortex--antivortex configurations in the XY bilayer
    model. Arrows indicate the local phase orientation, while
    $+$ and $-$ denote vortex and antivortex cores, respectively.
    (a) A composite vortex $(1,1)$ and a composite antivortex
    $(-1,-1)$, each formed by same-sign vortices in the two layers.
    The cores are shown aligned for simplicity.
    (b) A single-layer vortex--antivortex pair with charges
    $(1,0)$ and $(-1,0)$; the phase in the other layer is shown
    uniform as a schematic reference configuration.
    }
    \label{fig:fig1}
\end{figure}

Local constraints and explicit vortex suppression have also
been used to investigate BKT criticality in single-layer
XY models~\cite{Bietenholz2013}.
In this Letter, we provide a microscopic test of the composite-vortex mechanism in the XY bilayer model by combining analytical calculations, finite-size scaling, and selective constraints on interlayer vorticity. We connect the common-twist helicity modulus to the surviving symmetry under simultaneous phase rotations and obtain consistent transition temperatures from stiffness and correlation-length analyses. In particular, our results support a BKT transition driven by the unbinding of composite vortices and antivortices, as illustrated in Fig.~\ref{fig:fig1}(a). On the other hand, the long-distance confinement of single-layer vortices [Fig.~\ref{fig:fig1}(b)] prevents an independent single-layer BKT transition.
We also show when vortices of the same sign are not allowed to occupy the same plaquette in both layers, neither signature of the transition is seen. The vortex configurations that remain allowed do not drive the transition on their own. This intervention probes how microscopic interlayer vortex configurations affect collective phase rigidity and provides an additional test of their role in the transition.

\textit{The model.} We consider two coupled XY layers on a square lattice of linear size $L$ described by the Hamiltonian
\begin{equation}\label{eq:bilayer-model}
        \frac{H}{J_x} = -
        \sum_{\substack{\nu=1,2 \\ \langle ij\rangle}}
        \cos{(\phi^\nu_i-\phi^\nu_j)} 
        - \tilde{J}_z
        \sum_{i}\cos{(\phi^1_i-\phi^2_i)}
\end{equation}
where $\tilde{J}_z=J_z/J_x$, $\phi^\nu_i\in[0,2\pi)$ phase of the $\nu$-th layer, $i,j\in[1,...,L]$ spatial site indices. We assume periodic boundary conditions along each direction. 

The model~\eqref{eq:bilayer-model} with $J_z=0$ is invariant under independent rotations $\phi^\nu_i\to\phi^\nu_i+\alpha^\nu$ ($\alpha^\nu\in\mathbb{R}$ constant) and simultaneous reflection $\phi^\nu_i\to-\phi^\nu_i$, so the symmetry group is \(O(2)\times O(2)\), with $O(2)\simeq U(1)\rtimes\mathbb{Z}_2$; when $\tilde{J}_z>0$ the rotation symmetry is preserved only if it is simultaneous $\alpha^\nu=\alpha$, the symmetry group is therefore $O(2)_{\text{diag}}\simeq U(1)\rtimes\mathbb{Z}_2$ (the layer exchange $\phi^1\leftrightarrow\phi^2$ is an additional discrete symmetry). Since the interactions are short-ranged, the Mermin--Wagner~\cite{Mermin1966,Berezinskii1970} theorem forbids spontaneous breaking of the continuous $O(2)_{\rm diag}$ symmetry at any $T>0$, hence the long-range order. This leaves room for quasi-long-range order and a BKT transition, but it does not identify the excitations that drive it.\\

\textit{The bilayer stiffness.} As mentioned before a proper definition of the spin stiffness (SS) for the bilayer case is crucial~\cite{Cinti2025}. The SS is defined as the response of the system to a twist of the boundary conditions~\cite{Fisher1973}: in the single-layer model, it is the second derivative of the twisted free-energy density $f[\mathbf{v}]$ with respect to the twist velocity $\mathbf{v}$. In the bilayer, a different twist velocity $\mathbf{v}_\nu\in\mathbb{R}^3$ can in principle be applied to each layer, $\phi_i^\nu\to \phi_i^\nu+v_\nu x^\nu+v_z z^\nu$ (where we choose the $\mathbf{\hat{x}}$ direction exploiting the $O(2)_{\rm diag}$ symmetry), and the twisted Hamiltonian reads
\begin{equation}
    \begin{gathered}
    \frac{H[v_1, v_2, v_z]}{J_x}=
        -\sum_{\substack{\nu=1,2 \\ \langle ij\rangle}}
        \cos\big(\phi^\nu_i-\phi^\nu_j+v_\nu a\big)
        \\
        - \tilde{J}_z \sum_{i}\cos\big(\phi^1_i-\phi^2_i+v_z a+v_1x_i^1-v_2x_i^2\big)\,,
    \label{eq:H_twisted}
\end{gathered}
\end{equation}
where $(x_i^\nu,y_i^\nu, z_i^\nu)$ is the position of the site $i$ in the layer $\nu$, and $a$ is the lattice spacing (which we set $a=1$). The twisted free-energy density is $f[v_1, v_2, v_z]$. In general, we could define a directional derivative along any direction in the twist space. However, as shown in the Supplemental Material, choosing $v_1\neq v_2$ generates contributions to the helicity modulus that scale as $L^2$ because of the $v_1 x_i^1-v_2 x_i^2$ term in Eq.~\eqref{eq:H_twisted}, preventing a proper thermodynamic limit. This result is also expected on symmetry grounds, since the helicity modulus measures the response to a twist along a continuous symmetry direction. For $\tilde{J}_z\neq0$ the model symmetry is $O(2)_{\rm diag}$, as discussed above.  With this choice, we are left with only two directional derivatives along $v_1=v_2=v$ that correspond to an in plane response and along $v_z$ that corresponds to the out of plane response.

Defining $E_\nu=J_x\sum_{\langle ij\rangle_x}\cos{(\phi^\nu_i-\phi^\nu_j)}$ and $I_\nu=J_x\sum_{\langle ij\rangle_x}\sin{(\phi^\nu_i-\phi^\nu_j)}$, with $\langle ij\rangle_x$ nearest-neighbor along the $x$ direction, we obtain the second derivative with respect to $v$ ($v_z = 0$) which we call $\Upsilon^{\text{tot}}$\footnote{This corresponds to ${\rm Y}_{tot}^{\parallel}/2$ in~\cite{Cinti2025}.}
\begin{equation}
    \Upsilon^{\text{tot}}= \frac{1}{2L^2J_x}\left[ \langle E_1\rangle + \langle E_2\rangle -\beta\langle( I_1 + I_2 )^2\rangle \right]
    \label{eq:stiffness}
\end{equation}
where we used $\langle I_1+I_2\rangle=0$, which follows from the invariance of the Hamiltonian under the simultaneous reflection $\phi^\nu_i\to-\phi^\nu_i$ of both layers (a symmetry also for $\tilde{J}_z\neq0$, since the interlayer term depends only on $\phi^1-\phi^2$), under which $I_\nu\to-I_\nu$. $\Upsilon^{\text{tot}}$ represent the response to a uniform current (between the two layers) in the x-direction.

On the other hand, the second derivative with respect to $v_z$ ($v_1=v_2=0$) that we call $\Upsilon^{\text{trans}}$ is given by
\begin{equation}
    \Upsilon^{\rm trans} = \left.\frac{1}{\tilde{J}_z}\frac{\partial^2 f[0,0,v_z]}{\partial v_z^2}\right|_{v_z=0}=\frac{1}{L^2\tilde{J}_z}\left[ \langle E_z\rangle -\beta\langle I_z^2\rangle \right]\,.
\end{equation}
where $E_z=J_z\sum_{i}\cos{(\phi^1_i-\phi^2_i)}$ and $I_z=J_z\sum_{i}\sin{(\phi^1_i-\phi^2_i)}$. We note that if we had chosen open boundary conditions along the $z$ direction, $\Upsilon^{\rm trans}$ would have been identically zero since the twist corresponds to a gauge transformation. As shown below, only $\Upsilon_{\rm tot}$ exhibits the finite-size scaling characteristic of a BKT transition, whereas $\Upsilon_{\rm trans}$ remains noncritical.\\

\textit{Continuous field approximation.} 
To identify the topological excitations associated with the surviving continuous symmetry, it is useful to consider the continuum limit of Eq.~\eqref{eq:bilayer-model}:
\begin{equation}
    \frac{H}{J_x} = 
    \int d^2\mathbf{x}\,
    \left[
    \frac{1}{2}\sum_{\nu=1,2}
    \left(\nabla\phi^\nu(\mathbf{x})\right)^2
    -\tilde{J}_z \cos{\left(\phi^1(\mathbf{x})-\phi^2(\mathbf{x})\right)}
    \right].\label{eq:lowtemp}
\end{equation}

This Hamiltonian is invariant under the same continuous symmetry transformations as the lattice model \eqref{eq:bilayer-model}, namely the diagonal group $O(2)_{\text{diag}}$.\\

Introducing the center of mass $\psi=(\phi^1+\phi^2)/2$ and relative $\eta=\phi^1-\phi^2$ fields, equation~\eqref{eq:lowtemp} becomes a sum of two decoupled fields,
\begin{equation}\label{eq:com-rm}
    \frac{H}{J_x} = 
    \int d^2\mathbf{x}\,
    \left[
    \frac{J_\psi}{2}\left(\nabla\psi\right)^2 +
    \frac{J_\eta}{2}\left(\nabla\eta\right)^2 -
    \tilde{J}_z \cos{\eta}
    \right],
\end{equation}
where $J_\psi=2$ and $J_\eta=1/2$.
The $\psi$ sector is a standard XY model in the continuous approximation, whereas the $\eta$ sector is described by a sine-Gordon theory. The $\psi$ field in~\eqref{eq:com-rm} has $O(2)$ symmetry group; $\eta$ has only discrete symmetries. For small $\eta$, $\tilde{J}_z\cos\eta\simeq-\tfrac{\tilde{J}_z}{2}\eta^2$, it can be shown~\cite{Kardar2007} that $\eta$ acquires a  mass $m^2=\tilde{J}_z/J_\eta$, so that the connected correlations of $\eta$ are then short-ranged,
\begin{equation}\label{eq:eta-fluctuation}
\langle \eta(\mathbf{x})\,\eta(\mathbf{0})\rangle_{\rm c}\, \propto\, e^{-|\mathbf{x}|/\xi_J},
\end{equation}
where $\xi_J\sim \sqrt{J_\eta/\tilde{J}_z}$ is the locking length that prevents $\eta$ from acquiring long-range order. Locking of the $\eta$ field implies that only the $\psi$ sector retains long-wavelength critical fluctuations. Consequently, for any finite $\tilde J_z$, the BKT transition is governed by vortices of the field $\psi$  with topological charge $|q_\psi|=1$, which correspond to the locked $(1,1)$ excitations of the original bilayer model (Fig~\ref{fig:fig1}(a)).

In the Renormalization Group language for $\tilde J_z>0$ the cosine in~\eqref{eq:com-rm} is relevant for $K_\eta>1/4\pi$, i.e.\ for $T<4\pi J_\eta$~\cite{Kardar2007}: it grows under RG and, beyond the scale $\xi_J$, locks $\eta$ at its minimum, suppressing its long-wavelength fluctuations. The $\eta$ sector is then massive and does not contribute to the critical behavior, which is controlled only by the $\psi$ vortices. For $\ell>\ln\xi_J$ the $\psi$ sector obeys the Kosterlitz--Thouless equations~\cite{Kosterlitz2013}
\begin{subequations}
    \begin{align}
        &\frac{dy_{\psi}}{d\ell}=\left(2-\pi K_\psi\right)y_{\psi},\\
        &\frac{dK_\psi^{-1}}{d\ell}=8\pi^3\,y_{\psi}^2,
    \end{align}
\end{subequations}
where $y_\psi$ the vortex fugacity, $K_\psi=\beta J_\psi$. The vortex fugacity becomes irrelevant if the flow ends at $K_\psi>2/\pi$, and the transition is reached when the renormalized stiffness takes the universal value $K_\psi^*=2/\pi$. Since $K_\psi=2K$ with $K\equiv\beta\Upsilon$, this corresponds to $K_c=1/\pi$. Therefore, the renormalized stiffness satisfies $K_c=1/\pi$ at criticality, implying a universal jump $\Upsilon=T/\pi$. However, the value of $T_c$ is not universal and depends on $\tilde J_z$ as well as the microscopic details of the lattice model. In particular, it is not obtained by imposing $\beta J_\psi=2/\pi$, which would use the bare stiffness. The RG analysis is used here only to identify the excitations and the value of the jump; $T_c$ is determined from the simulations.

We note that the definition~\eqref{eq:stiffness} with $v_1=v_2$, applied to the continuum approximation model~\eqref{eq:lowtemp}, coincides with the usual single layer definition for the stiffness corresponding to the center mass field. However, since the separation between center-of-mass and relative-motion is only true in the continuous approximation, the critical temperature of the model~\eqref{eq:bilayer-model} will strongly depend on the inter-layer coupling. In view of this remark, we note that the definition $K_\psi = \beta J_\psi = 2K$ is only valid in the approximated model, in the following, when we analyze the full problem $K=\beta\Upsilon$. The continuum analysis is used here solely to identify the relevant topological excitations and to clarify the physical origin of the proposed helicity-modulus definition.\\

\textit{Results.} 
Having identified the helicity modulus associated with the surviving symmetry $O(2)_{\rm diag}$, we now test its critical behavior by means of Monte Carlo simulations combining Wolff cluster updates and Metropolis single-spin moves~\cite{Wolff1989, Metropolis1953, Ponticelli2026}.
\begin{figure}
    \centering
    \includegraphics[width=1.0\linewidth]{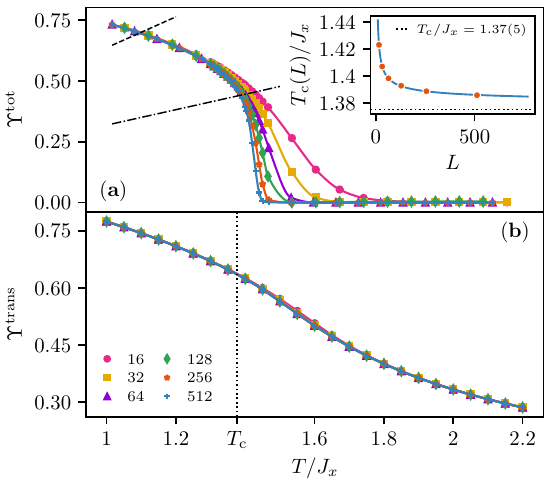}
    \caption{In panel (a) we show the total SS $\Upsilon^{\rm tot}$, Eq.~\eqref{eq:stiffness}, as a function of $T/J_x$ for different system sizes $L=16$--$512$ at $\tilde J_z=1$. The dot-dashed line is $T/\pi$, the universal jump associated with the $(1,1)$ excitations; the dashed line is $2T/\pi$, the jump of a single layer. Inset: critical temperature $T_c(L)$, defined as the intersection of $\Upsilon^{\rm tot}$ with $T/\pi$, as a function of $L$. The solid line is the fit with Eq.~\eqref{eq:scaling}, which gives $T_c/J_x=1.37(5)$ (dotted line). In panel (b) we show $\Upsilon^{\rm trans}$ as a function of $T/J_x$ for the same set of parameters of panel (a)}
    \label{fig:Fig2}
\end{figure}
In Fig.~\ref{fig:Fig2}(a) we show $\Upsilon^{\rm tot}$ as a function of temperature for different sizes, $L$, at inter-layer coupling $\tilde{J}_z=1$. Following the consolidated method for the estimation of the critical temperature~\cite{Boninsegni2021, Hsieh2013} we define $T_C(L)$ as the intersection between $\Upsilon^{\rm tot}$ and the straight line $T/\pi$ (dotted-dashed line in Fig.~\ref{fig:Fig2}(a)) where the coefficient of $T$, $1/\pi$, is the value of the universal jump estimated above from the RG approach. We recall that the excitations related to the universal jump $1/\pi$ are the vortices $(1,1)$ in the model (\ref{eq:bilayer-model}).
In Fig.~\ref{fig:Fig2}(a) we also show the straight line for the single layer BKT universal jump ($2T/\pi$, the dashed line) that in the present model could be simplistically associated to the $(1,0)$ vortex excitations Fig 1(b). This line intersects $\Upsilon^{\rm tot}$ in a non critical region, since there are no size effects. This preliminary analysis seems to confirm that the vortices responsible for the BKT unbinding transition are associated with a $1/\pi$ universal jump and, as we will discuss later, are of (1,1) kind. While the dominance of these excitations is expected in the strong-coupling regime, where the interlayer interaction is the largest energy scale, it is far less obvious that the same mechanism survives down to intermediate and weak couplings. As shown below, the numerical results consistently indicate that $(1,1)$ excitations are the only vortices involved in the unbinding mechanism underlying the BKT transition for any finite interlayer coupling. 

In the inset of Fig~\ref{fig:Fig2}(a) we show how, exploiting the size effect of $T_c(L)$, 
\begin{equation}
T_c(L)=T_c+\frac{a}{(\log(L/L_0))^2}
\label{eq:scaling}
\end{equation}
(where $Tc(L)$ is obtained as the cross point between the $\Upsilon(L)$ and the straight line $T/\pi$) it is possible to estimate the BKT critical temperature $T_c$. The fit describes the data over nearly two decades in system size, providing strong evidence for BKT scaling driven by the unbinding of $(1,1)$ vortex pairs. As shown in Fig.~\ref{fig:Fig2}(b), $\Upsilon^{\rm trans}$ does not exhibit any critical finite-size scaling and therefore does not signal the transition. At the critical temperature, we observe a minimum in the second derivative of $\Upsilon^{\rm trans}$, see SM.

In order to further support the idea that the universal jump is $1/\pi$, we systematically compare the critical temperature extracted with eq.(\ref{eq:scaling}) with an independent approach based on the behavior of the correlation length, defined as~\cite{Nui2018}
\begin{equation}
    \xi = \frac{1}{2\sin(\pi/L)} \sqrt{\frac{\langle m(\vec{0})^2 \rangle}{\langle m(\vec{k}_0)^2 \rangle} - 1}
    \label{eq:corr-len-1}
\end{equation}
where $m(\Vec{k})$ is the discrete Fourier transform of the magnetization calculated at zero momentum and at $\Vec{k}_0=(2\pi/L, 0)$.
Indeed, in a BKT transition $\xi/L$ does not depend on $L$ at $T=T_c$~\cite{Nui2018}, providing a method for estimating the critical temperature that does not require the value of the universal jump~\cite{Xiao2025, Tomita2002}.

\begin{figure}[ht]
     \centering
     \includegraphics[width=1.0\linewidth]{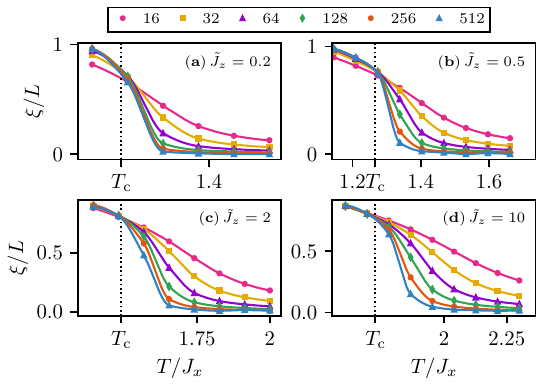}
     \caption{Correlation length ratio $\xi/L$, Eq.~\eqref{eq:corr-len-1}, as a function of $T/J_x$ for $L=16$--$512$ and interlayer coupling \textbf{(a)} $\tilde J_z=0.2$, \textbf{(b)} $0.5$, \textbf{(c)} $2$, \textbf{(d)} $10$. The vertical dotted line marks the critical temperature $T_c$ obtained from the finite-size scaling of the stiffness, Eq.~\eqref{eq:scaling}. Eq.~\eqref{eq:corr-len-1} is valid only for $T>T_c$.}
     \label{fig:Fig3}
 \end{figure}

In Fig.~\ref{fig:Fig3} we show the comparison: the critical temperatures extracted from the SS data with the help of eq.~\eqref{eq:scaling} (vertical dashed lines) cross the $\xi/L$ curves when they do not depend on $L$ (note that the definition~\eqref{eq:corr-len-1} is correct only for $T>T_c$)~\footnote{In Ref.~\cite{Xiao2025} $T_c$ is obtained by cutting the curves $\xi(T)/L$ at a fixed, arbitrarily chosen value of the ratio $\xi/L$ (a horizontal line in Fig.~\ref{fig:Fig3}), and by fitting the resulting size-dependent crossing temperatures $T(L)$ with the form of Eq.~\eqref{eq:scaling}. The cutting value is varied until the extrapolated $T_c$ no longer depends on it. In the SM a quantitative analysis shows that the critical temperature extracted via the SS coincides with that obtained from this method.}. The agreement between these two completely independent determinations of $T_c$ provides a nontrivial validation of both the proposed helicity modulus and the identification of the $(1,1)$ vortices as the relevant critical excitations.

The above analysis implies that when $\tilde{J}_z\rightarrow 0^+$ the transition is still controlled by $(1,1)$ excitation while at $\tilde{J}_z=0$ the two layers decouple exactly and the two layers undergo two independent BKT transitions controlled by a vortex--anti-vortex pair excited only in one layer, therefore giving universal $2/\pi$ jump. In this sense $\tilde{J}_z=0$ is singular: for any finite coupling, the transition is controlled by $(1,1)$ excitations, whereas at exactly $\tilde J_z=0$ the two layers decouple and recover the standard single-layer BKT scenario.

\begin{figure}[ht]
    \centering
    \includegraphics[width=1.0\linewidth]{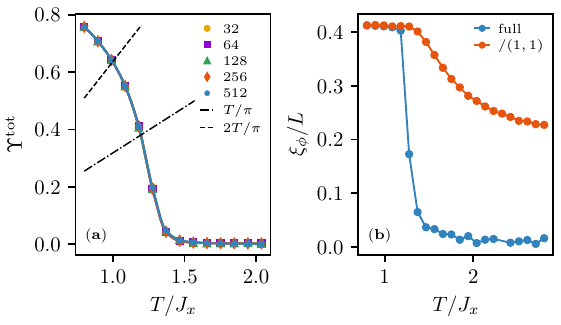}
    \caption{Monte Carlo results at $\tilde J_z=0.2$ with the $(1,1)$ excitations suppressed. \textbf{(a)} Total stiffness $\Upsilon^{\rm tot}$, Eq.~\eqref{eq:stiffness}, as a function of $T/J_x$ for $L=32$--$512$: the curves for different sizes coincide. The dot-dashed and dashed lines are $T/\pi$ and $2T/\pi$, as in Fig.~\ref{fig:Fig2}(a). \textbf{(b)} Phase correlation length $\xi_\phi/L$, Eq.~\eqref{eq:corr-len-2}, as a function of $T/J_x$ at $L=128$, for the model without $(1,1)$ excitations (orange) and for the full model (blue).}
    \label{fig:Fig4}
\end{figure}

Until now, our claim that the $(1,1)$ excitations are the only ones relevant for the BKT transition has been based on clear but indirect numerical evidence. As a more direct test, we perform MC simulations in which all configurations containing $(1,1)$ excitations are removed, and we measure the spin stiffness (SS) and the phase correlation length $\xi_\phi$,
\begin{equation}\label{eq:corr-len-2}
    \xi_\phi^\nu = \frac{1}{2} \sqrt{\frac{\int{\rm d}^2 \mathbf{x}\, \mathbf{x}^2 \langle\cos(\phi(\mathbf 0)-\phi(\mathbf x))\rangle}{\int{\rm d}^2 \mathbf{x}\, \langle\cos(\phi(\mathbf 0)-\phi(\mathbf x))\rangle}}\,.
\end{equation}
Above $T_c$, for $L\gg\xi$, the~\eqref{eq:corr-len-1} and~\eqref{eq:corr-len-2} coincides. The $(1,1)$ excitations are suppressed by rejecting every Metropolis update that would generate a $(1,1)$ vortex on any of the plaquettes sharing the updated spin. In this case, we did not use the Wolff upgrade scheme. This is equivalent to adding to the Hamiltonian an infinite on-plaquette repulsion between the vorticities of the two layers. Although computationally more demanding, Eq.~\eqref{eq:corr-len-2} is valid at all temperatures, unlike Eq.~\eqref{eq:corr-len-1}, which holds only for $T>T_c$. Due to the exchange layer symmetry, $\xi_\phi^\nu=\xi_\phi$. The results are shown in Fig.~\ref{fig:Fig4}.
It is clear from panel \textbf{(a)} that $\Upsilon^{\rm tot}$ does not show any size scaling signaling that the exclusion of excitations $(1,1)$ prevents the system  from undergoing a phase transition. Furthermore, in panel \textbf{(b)},  $\xi_\phi$ always shows  a value proportional to $L$. This provides strong evidence that the system is always in the ordered phase (this point is further investigated in the SM where we show the correlation function $C(r)=\langle\cos{(\phi(0)-\phi(r))}\rangle$). This observation constitutes a direct numerical test of our central claim: once the locked vortices $(1,1)$ are removed, no mechanism capable of driving a BKT transition survives.

A natural question is then why vortex--antivortex pairs confined to a single layer fail to drive a BKT transition, despite being the relevant excitations in the decoupled limit. A suggestive answer comes from the continuous field approximation that can be solved in a semi-analytical way~\cite{Cataudella1990} at $T=0$ replacing $\cos{\left[\phi^1(\mathbf{x})-\phi^2(\mathbf{x})\right]}$ with $-\left(\phi^1(\mathbf{x})-\phi^2(\mathbf{x})\right)^2/2$ in Eq. (\ref{eq:bilayer-model}). In this approximation it can be shown~\footnote{See \emph{Asymptotic vortices interaction behavior} section in the Supplemental Material.} that the energy needed to excite  a  vortex-antivortex  pair in only one layer along the $x$-axis takes the following asymptotic form
\begin{eqnarray}
E=4\pi K\{ \ln (2 r_0) + O[\gamma^2 r_0^2] \},&& \gamma r_0\mapsto 0\\
E=4\pi^2 K \gamma r_0 , && \gamma r_0\mapsto \infty
\end{eqnarray}
where $\gamma^2={\tilde{J}_z}/{a^2}$ and $2 r_0$ is the vortex-antivortex distance.

A vortex-antivortex pair, when excited only in a layer, does not interact logarithmically at long distances ($r_0\gg{a}/{\sqrt{\tilde{J}_z}}$) due to the screening effect of the other layer preventing the vortex-antivortex pair unbinding needed to trigger the BKT transition. This result has been confirmed beyond the continuous field approximation and at finite temperatures by MC calculations~\cite{Weber1991}.\\

\textit{Conclusions.}
Analytical considerations and Monte Carlo simulations support
a BKT transition in the XY bilayer driven by the unbinding
of composite vortices and antivortices, whose same-sign
constituents are locked across the layers.
The common-twist helicity modulus probes the collective
phase rigidity associated with simultaneous phase rotations,
while the confinement of single-layer vortices in the
phase-locked regime prevents an independent single-layer
BKT transition.

Finite-size analyses of the stiffness and correlation length yield consistent transition temperatures throughout the investigated coupling range. Remarkably, when same-sign vortices are forbidden from occupying corresponding plaquettes in the two layers, both signatures of the transition disappear: the stiffness becomes independent of system size, while the correlation length remains of order $L$ at all investigated temperatures. Thus, the remaining allowed vortex configurations are insufficient to drive the transition. This result highlights the sensitivity of collective phase rigidity to the microscopic arrangement of interlayer vortices.

Our results clarify the distinction between collective phase
rigidity and interlayer phase locking, relevant to coherence
and transport measurements in coupled superconductors.
Building on studies of thermal fluctuations in topological
superconductors~\cite{Bauer2013}, a natural extension is to
investigate the robustness of mean-field topological phases
against spatial fluctuations of the common and relative
condensate phases in multiband systems, including oxide-based nanostructures~\cite{Perroni2019}.
Incorporating these fluctuations into dissipative descriptions
of superconducting dynamics~\cite{Nava2023,Nava2024}
could further elucidate how phase coherence and vortex
configurations affect topological protection out of equilibrium.

\section{Acknowledgments}
C.A.P. acknowledges funding from IQARO (Spin-orbitronic Quantum Bits in Reconfigurable 2DOxides) project of the European Union’s Horizon Europe research and innovation programme under grant agreement n. 101115190. 

\bibliography{bibliography}

\end{document}


\title{Supplemental Material to "Interlayer vortex pairs drive the Berezinskii-Kosterlitz-Thouless transition in the XY bilayer model"}

\author{A. Ponticelli \orcidlink{0009-0004-8987-5854}}
\affiliation{%
 Dip. di Fisica E. Pancini - Università di Napoli Federico II - I-80126 Napoli, Italy
 }
\affiliation{%
INFN, Sezione di Napoli - Complesso Universitario di Monte S. Angelo - I-80126 Napoli, Italy
}%
\author{L. Salasnich \orcidlink{0000-0003-0817-4753}}
\affiliation{%
 Dipartimento di Fisica e Astronomia “Galileo Galilei”, Universita` di Padova, Via Marzolo 8, 35131 Padova, Italy
 }
\affiliation{%
Istituto Nazionale di Ottica (INO) del Consiglio Nazionale delle Ricerche (CNR), Sezione di Sesto Fiorentino, Via Nello Carrara 2, 50019 Sesto Fiorentino, Italy
}%
\author{A. De Candia \orcidlink{0000-0002-9869-1297}}
\author{G. De Filippis \orcidlink{0000-0003-0557-3556}}
\author{V. Cataudella \orcidlink{0000-0002-1835-1429}}
\author{C. A. Perroni \orcidlink{0000-0002-3316-6782}}
\affiliation{ INFN, Sezione di Napoli - Complesso Universitario di Monte S. Angelo - I-80126 Napoli, Italy }
\affiliation{ SPIN-CNR and Dip. di Fisica E. Pancini - Università di Napoli Federico II - I-80126 Napoli, Italy }

\begin{abstract}
This Supplemental Material contains the derivations supporting the Letter.
First we define the helicity modulus of the XY
bilayer for a generic twist direction $\mathbf{n}=(n_1,n_2)$ in the
$(\mathbf{v}_1,\mathbf{v}_2)$ plane. We show that for $n_1=n_2$, the
direction associated with the $O(2)_{\rm diag}$ symmetry, all the
contributions of the interlayer term vanish identically, and we obtain the
estimator in terms of link energies and currents used in the Monte Carlo
simulations. The Gaussian limit is worked out as a consistency check. Finally, we rewrite the continuum model in terms of the
center-of-mass and relative fields, give the Kosterlitz--Thouless
equations of the center-of-mass sector, and show that the cosine of the
relative field is relevant and locks it beyond the scale $\xi_J$.
\end{abstract}

\maketitle

\section{Total stiffness of the bilayer system}
\label{sec:SM_stiffness}

The stiffness is the response function to an external twist on the original field~\cite{Fisher1973}. Since the two layers are distinct, we introduce two independent twists $\phi^\nu\to\phi^\nu+\mathbf{v}_\nu\cdot\mathbf{x}$, with $\mathbf{v}_\nu=v_\nu\hat{\mathbf{u}}_x$, where $\hat{\mathbf{u}}_x$ is the unit vector along the twist direction $x$. Since the twists are parallel to $\hat{\mathbf{u}}_x$, the derivatives with respect to $\mathbf{v}_\nu$ are understood as the $x$ component of the gradient, i.e.\ derivatives with respect to the scalar $v_\nu$:
\begin{equation}
    \partial_{\mathbf{v}_\nu}\equiv\hat{\mathbf{u}}_x\cdot\nabla_{\mathbf{v}_\nu}=\frac{\partial}{\partial v_\nu}\,.
    \label{eq:SM_deriv_conv}
\end{equation}
The twisted Hamiltonian reads
\begin{equation}
    H[\mathbf{v}_1,\mathbf{v}_2]=
        -J_x \sum_{\substack{\nu=1,2 \\ \langle ij\rangle}}
        \cos\big(\phi^\nu_i-\phi^\nu_j+\mathbf{v}_\nu\cdot(\mathbf{x}^\nu_i-\mathbf{x}^\nu_j)\big)
        - h \sum_{i}\cos\big(\phi^1_i-\phi^2_i+(\mathbf{v}_1-\mathbf{v}_2)\cdot\mathbf{x}_i\big)\,.
    \label{eq:SM_twisted}
\end{equation}
As defined in the Letter, the total stiffness is the directional derivative of the twisted free-energy density $f$ along $\mathbf{n}=(n_1,n_2)$, with $n_1^2+n_2^2=1$,
\begin{equation}
    \Upsilon^{\text{tot}}=\frac{1}{J_x}\left.D^2_{\mathbf{n}}f[\mathbf{v}_1,\mathbf{v}_2]\right|_{\mathbf{v}_\nu=0}
    =\frac{1}{J_x}\left[
    n^2_1\frac{\partial^2f}{\partial \mathbf{v}_1^2}
    +n^2_2\frac{\partial^2f}{\partial \mathbf{v}_2^2}
    +2n_1 n_2\frac{\partial^2f}{\partial \mathbf{v}_1\partial \mathbf{v}_2}
    \right]_{\mathbf{v}_\nu=0},
    \label{eq:SM_stiffness_0}
\end{equation}
where each term is related to the Hamiltonian derivatives by
\begin{equation}
    \left.\frac{\partial^2 f}{\partial \mathbf{v}_a\partial \mathbf{v}_b}\right|_{\mathbf{v}_1=\mathbf{v}_2=0}
    =\frac{1}{L^2}
    \left[
    \langle\partial_{\mathbf{v}_a}\partial_{\mathbf{v}_b}H\rangle
    -\beta\Big(\langle\partial_{\mathbf{v}_a}H\,\partial_{\mathbf{v}_b}H\rangle
    -\langle\partial_{\mathbf{v}_a}H\rangle\langle\partial_{\mathbf{v}_b}H\rangle\Big)
    \right]_{\mathbf{v}_1=\mathbf{v}_2=0}.
    \label{eq:SM_Upsilon_ab}
\end{equation}

\subsection{Stiffness in the continuous field approximation}
\label{sec:SM_strong}

As in the standard Kosterlitz--Thouless calculation, we expand the cosines to second order and take the continuum limit on the square $\mathbf{x}\in[0,L]^2$, with volume $V=L^2$:
\begin{equation}
    H[\mathbf{v}_1,\mathbf{v}_2]=
    \frac{1}{2}\int_{V}d^2\mathbf{x}\,
    \left[
    J_x(\nabla\phi^1+\mathbf{v}_1)^2
    +J_x(\nabla\phi^2+\mathbf{v}_2)^2
    +h\big(\phi^1-\phi^2+(\mathbf{v}_1-\mathbf{v}_2)\cdot\mathbf{x}\big)^2
    \right].
    \label{eq:SM_gauss}
\end{equation}
We further assume that the fields are spatially uniform and locked, $\partial_x\phi^\nu=\partial_y\phi^\nu=0$ for $\nu=1,2$ and $\phi^1=\phi^2$. The first derivatives, evaluated at $\mathbf{v}_1=\mathbf{v}_2=0$, are
\begin{align}
    \partial_{\mathbf{v}_1}H&=\int d^2x\,\left[J_x\,\partial_x\phi^1+h\,x(\phi^1-\phi^2)\right]=0\,,\\
    \partial_{\mathbf{v}_2}H&=\int d^2x\,\left[J_x\,\partial_x\phi^2-h\,x(\phi^1-\phi^2)\right]=0\,,
\end{align}
and vanish within this approximation, so that the fluctuation terms in \eqref{eq:SM_Upsilon_ab} are neglected. The second derivatives are
\begin{equation}
    \partial^2_{\mathbf{v}_1}H=\partial^2_{\mathbf{v}_2}H=\int d^2x\,(J_x+hx^2)=J_xL^2+h\frac{L^4}{3}\,,\qquad
    \partial_{\mathbf{v}_1}\partial_{\mathbf{v}_2}H=-h\int d^2x\,x^2=-h\frac{L^4}{3}\,.
\end{equation}
Inserting into~\eqref{eq:SM_Upsilon_ab} and~\eqref{eq:SM_stiffness_0} we obtain
\begin{equation}
    \Upsilon^{\text{tot}}=\frac{1}{J_x}\left[J_x+(v_1^2+v_2^2-2v_1v_2)\,h\frac{L^2}{3}\right]
    =1+(v_1-v_2)^2\,\frac{h}{J_x}\frac{L^2}{3}\,.
    \label{eq:SM_strong_result}
\end{equation}
The term proportional to $hL^2$ vanishes only for $v_1=v_2$, i.e.\ when the two layers are twisted by the same amount, so that the inter-layer coupling is not twisted. In this case $\Upsilon^{\text{tot}}=1$.

\subsection{General calculation}
\label{sec:SM_general}

Without any expansion of \eqref{eq:SM_twisted}, we split
\begin{equation}
    H[\mathbf{v}_1,\mathbf{v}_2]=H_1[\mathbf{v}_1]+H_2[\mathbf{v}_2]+H_{12}[\mathbf{v}_1,\mathbf{v}_2]\,,
\end{equation}
where $H_{12}$ is the interlayer term and depends on the twists only through $\mathbf{v}_1-\mathbf{v}_2$. It follows that
\begin{equation}
    \partial_{\mathbf{v}_2}H_{12}=-\partial_{\mathbf{v}_1}H_{12}\,,\qquad
    \partial^2_{\mathbf{v}_2}H_{12}=\partial^2_{\mathbf{v}_1}H_{12}\,,\qquad
    \partial_{\mathbf{v}_1}\partial_{\mathbf{v}_2}H_{12}=-\partial^2_{\mathbf{v}_1}H_{12}\,.
    \label{eq:SM_relations}
\end{equation}
Moreover, $H_\nu$ depends only on $\mathbf{v}_\nu$, so $\partial_{\mathbf{v}_1}\partial_{\mathbf{v}_2}H_\nu=0$.
Let $C=\partial_{\mathbf{v}_1}H_{12}$, $A=\partial_{\mathbf{v}_1}H_1+C$ and $B=\partial_{\mathbf{v}_2}H_2-C$.
Inserting \eqref{eq:SM_Upsilon_ab} into \eqref{eq:SM_stiffness_0} (with $V=L^2$),
\begin{equation}
\begin{split}
    J_xV\,\Upsilon^{\text{tot}}
    &=n_1^2\langle\partial^2_{\mathbf{v}_1}H\rangle+n_2^2\langle\partial^2_{\mathbf{v}_2}H\rangle
    +2n_1n_2\langle\partial_{\mathbf{v}_1}\partial_{\mathbf{v}_2}H\rangle\\
    &\quad-\beta\Big(\langle(n_1A+n_2B)^2\rangle-\langle n_1A+n_2B\rangle^2\Big).
\end{split}
\end{equation}
By \eqref{eq:SM_relations}, the second-derivative contributions of $H_{12}$ sum to
$(n_1^2+n_2^2-2n_1n_2)\langle\partial^2_{\mathbf{v}_1}H_{12}\rangle=(n_1-n_2)^2\langle\partial^2_{\mathbf{v}_1}H_{12}\rangle$.
Similarly, defining $S_{\mathbf{n}}=n_1\partial_{\mathbf{v}_1}H_1+n_2\partial_{\mathbf{v}_2}H_2$, we have $n_1A+n_2B=S_{\mathbf{n}}+(n_1-n_2)\,C$. Hence, for any $\mathbf{n}$,
\begin{equation}
\begin{split}
    J_xV\,\Upsilon^{\text{tot}}
    &=n_1^2\langle\partial^2_{\mathbf{v}_1}H_1\rangle+n_2^2\langle\partial^2_{\mathbf{v}_2}H_2\rangle
    -\beta\Big(\langle S_{\mathbf{n}}^2\rangle-\langle S_{\mathbf{n}}\rangle^2\Big)\\
    &\quad+(n_1-n_2)^2\Big[\langle\partial^2_{\mathbf{v}_1}H_{12}\rangle-\beta\big(\langle C^2\rangle-\langle C\rangle^2\big)\Big]\\
    &\quad-2\beta\,(n_1-n_2)\Big(\langle S_{\mathbf{n}}C\rangle-\langle S_{\mathbf{n}}\rangle\langle C\rangle\Big).
\end{split}
    \label{eq:SM_general_intermediate}
\end{equation}

The first line involves only the intralayer terms. The second and third lines contain the response of the interlayer coupling to the relative twist $\mathbf{v}_1-\mathbf{v}_2$, and are proportional to $(n_1-n_2)^2$ and $(n_1-n_2)$ respectively (in the Gaussian limit of the previous subsection, the second line is exactly the $hL^2/3$ term).

The choice $n_1=n_2$ is a matter of definition: it corresponds to the twist
associated with the global $O(2)_{\rm diag}$ symmetry $\phi^\nu\to\phi^\nu+\alpha$,
which remains a symmetry of $H$ even for $h\neq0$, since the
interlayer term depends only on $\phi^1-\phi^2$. As in Ref.~\cite{Fisher1973},
the stiffness is the response to a twist of a continuous symmetry; for
$n_1\neq n_2$ the definition would also include the response to the relative
twist $\mathbf{v}_1-\mathbf{v}_2$, which is not associated with any symmetry of
$H$ (it is broken by $h$) and is therefore not a stiffness in this sense.
For $n_1=n_2=1/\sqrt{2}$ all the contributions of $H_{12}$ vanish identically.

For $\nu=1,2$, summing over the links $\langle ij\rangle_x$ oriented along $x$ ($x_i-x_j=1$), we define
\begin{equation}
    E_\nu=J_x\sum_{\langle ij\rangle_x}\cos(\phi^\nu_i-\phi^\nu_j)\,,\qquad
    I_\nu=J_x\sum_{\langle ij\rangle_x}\sin(\phi^\nu_i-\phi^\nu_j)\,,
\end{equation}
so that $\partial^2_{\mathbf{v}_\nu}H_\nu=E_\nu$ and $\partial_{\mathbf{v}_\nu}H_\nu=I_\nu$ at $\mathbf{v}_\nu=0$. For $n_1=n_2=1/\sqrt{2}$ we have $S_{\mathbf{n}}=(I_1+I_2)/\sqrt{2}$, and \eqref{eq:SM_general_intermediate} gives
\begin{equation}
    \Upsilon^{\text{tot}}=\frac{1}{2J_xV}\left[
    \langle E_1+E_2\rangle
    -\beta\left(\langle(I_1+I_2)^2\rangle-\langle I_1+I_2\rangle^2\right)
    \right].
    \label{eq:SM_stiffness}
\end{equation}
The first term is the link energy (diamagnetic term) and the second is the variance of the total current. At $\mathbf{v}_\nu=0$ the Hamiltonian is invariant under $(\phi^1,\phi^2)\to(-\phi^1,-\phi^2)$, which flips the sign of $I_1+I_2$; therefore $\langle I_1+I_2\rangle=0$ and the last term in \eqref{eq:SM_stiffness} reduces to $-\beta\langle(I_1+I_2)^2\rangle$. In the Gaussian limit $\langle E_\nu\rangle\simeq J_xV$ and the current term vanishes, so \eqref{eq:SM_stiffness} gives $\Upsilon^{\text{tot}}=1$, consistent with the previous subsection.

\section{Renormalization Group Equations}\label{sec:SM_rg}

We introduce the fields $\psi=(\phi^1+\phi^2)/2$ and $\eta=\phi^1-\phi^2$, and the reduced Hamiltonian $\mathcal{H}=-\beta H$, so that the Boltzmann weight is $e^{\mathcal{H}}$. In the continuum limit, with $\beta h$ renamed $h$, it reads
\begin{equation}
    \mathcal{H} =
    -\int d^2\mathbf{x}\,
    \left[
    \frac{K_\psi}{2}\left(\nabla\psi\right)^2 +
    \frac{K_\eta}{2}\left(\nabla\eta\right)^2 -
    h \cos{\eta}
    \right],\label{sm-eq:com-rm}
\end{equation}
with $K_\psi=2\beta J_x$ and $K_\eta=\beta J_x/2$. The RG equations for the $\psi$ and $\eta$ sectors of~\eqref{sm-eq:com-rm} are well known~\cite{Kardar2007}. Let $y_\psi$ be the fugacity of the $\psi$ vortices and $y_\eta$ be that of the $\eta$ vortices. The $\psi$ sector is described by the standard continuous XY Hamiltonian and obeys the usual BKT RG equations
\begin{subequations}
    \begin{align}
        &\frac{dy_{\psi}}{d\ell}=\left[2-\pi K_\psi\right]y_{\psi}\,,\label{eq:psi-rg-a}\\
        &\frac{dK_\psi^{-1}}{d\ell}=4\pi^3y^2_{\psi}\,.\label{eq:psi-rg-d}
    \end{align}
\end{subequations}
The $\eta$ sector is described by the sine-Gordon model. If vortex excitations are allowed in it, the RG equations read
\begin{subequations}\label{eq:bilayer-rg}
    \begin{align}
        &\frac{dy_{\eta}}{d\ell}=\left[2-4\pi K_\eta\right]y_{\eta}\,,\label{eq:eta-rg-a}\\
        &\frac{dh}{d\ell}=\left(2-\frac{1}{4\pi K_\eta}\right)h\,,\label{eq:eta-rg-b}\\
        &\frac{dK_\eta^{-1}}{d\ell}=16\pi^3y_\eta^2-\frac{\pi^2h^2}{2}K_\eta^{-2}\,.\label{eq:eta-rg-c}
    \end{align}
\end{subequations}
However, the $\eta$ equations are not valid. The reason is that for $h\neq0$ the $\eta$ sector is massive: $h$ is relevant for $K_\eta>1/(8\pi)$ and locks $\eta$ on scales larger than locking length $\xi_J$.

\section{Estimate of $T_c$ from the correlation length}
\label{sec:Tc-xi}

Besides the finite-size scaling of $\Upsilon^{\rm tot}$, Eq.~(9), we estimate $T_c$ with the criterion of Ref.~\cite{Xiao2025}, which does not require the value of the universal jump. The curves $\xi_L(T)/L$, Eq.~(10), are cut at a fixed value $R$ of the ratio (a horizontal line in Fig.~3), and the resulting size-dependent crossing temperatures $T_L(R)$ are fitted with the same form as Eq.~(9),
\begin{equation}
	T_L(R) = T_c(R) + \frac{a}{\ln^2(L/L_0)} .
	\label{eq:fit-xi}
\end{equation}
The cutting value $R$ is varied until the extrapolated $T_c(R)$ no longer depends on it, and this value is taken as the estimate of $T_c$.

The use of Eq.~\eqref{eq:fit-xi} for $\xi_L/L$ is justified as follows. Above $T_c$ we assume the finite-size scaling form
\begin{equation}
	\frac{\xi_L(T)}{L} = F\!\left(\frac{L}{\xi_\infty(T)}\right),
	\label{eq:fss-xi}
\end{equation}
where $F$ is a finite-size scaling function and
\begin{equation}
	\xi_\infty(T) = A\, e^{B/\sqrt{t}}, \qquad t \equiv \frac{T - T_c}{T_c},
	\label{eq:xi-inf}
\end{equation}
is the correlation length of the infinite system, with $T_c$ the BKT temperature in the thermodynamic limit and $A$, $B$ nonuniversal constants. We set $F(T_{BKT}) = R^*$, where $R^* \equiv \lim_{L\to\infty} \xi_L(T_c)/L$.

For a fixed $R < R^*$, the condition $\xi_L(T_L)/L = R$ defines the pseudo-critical temperature $T_L(R)$. Setting $\rho_R \equiv F^{-1}(R)$, Eqs.~\eqref{eq:fss-xi} and \eqref{eq:xi-inf} give
\begin{equation}
	\xi_\infty(T_L) = \frac{L}{\rho_R}
	\quad\Longrightarrow\quad
	A\, e^{B/\sqrt{t_L}} = \frac{L}{\rho_R},
\end{equation}
with $t_L \equiv (T_L - T_c)/T_c$. Taking the logarithm,
\begin{equation}
	\frac{B}{\sqrt{t_L}} = \ln\!\left(\frac{L}{\rho_R A}\right),
\end{equation}
and hence
\begin{equation}
	T_L(R) = T_c \left[ 1 + \frac{B^2}{\ln^2(L/L_0)} \right],
	\label{eq:TL-xi}
\end{equation}
where $L_0 \equiv \rho_R A$. In our procedure we set $R = 0.7$ that is consistent with the asymptotic estimated value $R^*\simeq0.75(1)$~\cite{Hasenbusch2005}.

\begin{figure}[htbp]
  \centering
  \includegraphics[width=0.45\textwidth]{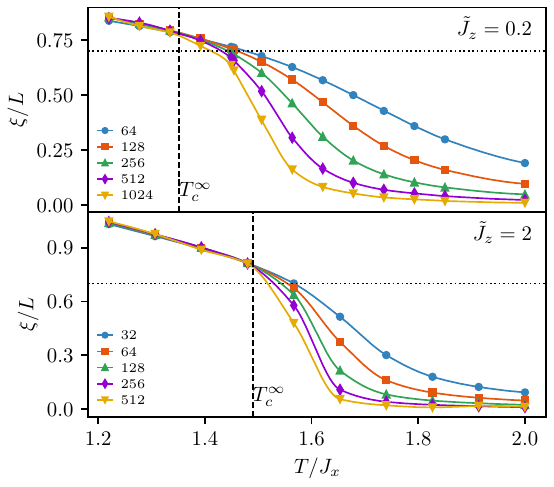}
  \hfill
  \includegraphics[width=0.45\textwidth]{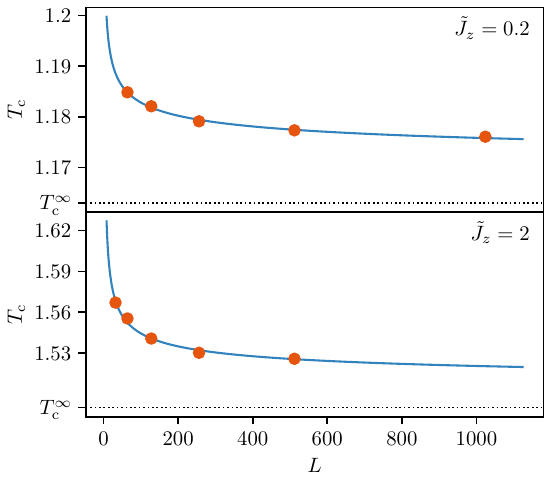}
  \caption{Left: rescaled correlation length $\xi_L/L$, Eq.~(10), as a function of temperature for several lattice sizes $L$ and two values of $\tilde{J}_z$. The horizontal dotted line marks the cutting value $R = 0.7$; its intersections with the curves give the pseudo-critical temperatures $T_L(R)$. The vertical dashed lines mark the estimates of $T_c$ obtained by extrapolating $T_L(R)$ with Eq.~\eqref{eq:fit-xi}. Right: corresponding finite-size scaling of $T_L(R)$ for the two values of $\tilde{J}_z$, with fits to Eq.~\eqref{eq:fit-xi}.}
\end{figure}

\section{Asymptotic vortex-antivortex interaction}
The continuous field approximation can be exploited  in a semi-analytical way~\cite{Cataudella1990} at $T=0$ replacing $\cos{\left[\phi^1(\mathbf{x})-\phi^2(\mathbf{x})\right]}$ with $-\left(\phi^1(\mathbf{x})-\phi^2(\mathbf{x})\right)^2/2$. It can be shown that the energy needed to excite  a  vortex-antivortex  pair of size $2r_0$ in only one layer along the $x$-axis takes the form
\begin{equation}
    E=K \left [ \gamma^2   \int  \theta^{pair}(\vec r)\left( \theta^{pair}(\vec r)+S(\vec r)  \right){\rm d}\vec r \right. \nonumber + \left. \int (\nabla\theta^{pair}(\vec r))^2 {\rm d}\vec r \right]
\end{equation}
where $\gamma^2={\tilde{J}_z}/{a^2}$, 
\begin{equation}
S(\vec r)=-\frac{\gamma^2}{2\pi}\int K_0(\gamma |\vec r-\vec{r'}|)\theta^{pair}(\vec {r'})d\vec {r'} ,
\end{equation}
and 
\begin{equation}
 \theta^{pair}(r_0)= \arctan\left[\frac{2 r_0 y}{r_0^2-(x^2+y^2)}\right] .  
\end{equation}
In general the energy can be obtained only numerically, but the asymptotic limits $\gamma a\ll1 $ and $\gamma a\gg 1$ can be obtained analytically. These limits are given by 
\begin{eqnarray}
E=4\pi K\{ \ln (2 r_0) + O[\gamma^2 r_0^2] \},&& \gamma r_0\mapsto 0\\
E=4\pi^2 K r_0 \gamma, && \gamma r_0\mapsto \infty.
\end{eqnarray}

A vortex-antivortex pair, when excited only in a layer, does not interact logarithmically at long distances ($r_0\gg{a}/{\sqrt{\tilde{J}_z}}$) due to the screening effect of the other layer preventing the vortex-antivortex pair unbinding needed to trigger the BKT transition. This result has been confirmed beyond the continuous field approximation and at finite temperatures by MC calculations~\cite{Weber1991}.\\

\bibliography{bibliography}